\documentclass[aps,physrev,superscriptaddress,amsmath,amssymb]{revtex4-2}

\usepackage{graphicx}
\usepackage{dcolumn}
\usepackage{bm}

\usepackage[margin=1in]{geometry}
\usepackage{amsmath, amssymb, bm}
\usepackage{siunitx}
\usepackage{physics}
\usepackage{graphicx}
\usepackage{booktabs}
\usepackage[hidelinks]{hyperref}
\usepackage{parskip}
\usepackage{bm}
\usepackage{subcaption}
\usepackage{bbold}

\begin{document}

\title{Radiation Treatment Planning with Quantum Walk-based Optimisation}

\author{Daniel C. Ralph}
\affiliation{Centre for Quantum Information, Simulation and Algorithms, The University of Western Australia, Perth, Australia}
\author{Jingbo Wang}
\email{jingbo.wang@uwa.edu.au}
\affiliation{Centre for Quantum Information, Simulation and Algorithms, The University of Western Australia, Perth, Australia}
\affiliation{Quantum Computing Solutions, QTensor Pty Ltd, Perth, WA, Australia}
\author{Martin A. Ebert}
\affiliation{Centre for Quantum Information, Simulation and Algorithms, The University of Western Australia, Perth, Australia}
\affiliation{Centre for Advanced Technologies in Cancer Research (CATCR), Perth, WA, Australia}
\affiliation{Australian Centre for Quantitative Imaging, Medical School, University of Western Australia, Crawley, WA, Australia}
\affiliation{Department of Radiation Oncology, Sir Charles Gairdner Hospital, Nedlands, WA, Australia}

\author{Jake Kendrick}
\affiliation{Centre for Quantum Information, Simulation and Algorithms, The University of Western Australia, Perth, Australia}
\affiliation{Centre for Advanced Technologies in Cancer Research (CATCR), Perth, WA, Australia}
\affiliation{Australian Centre for Quantitative Imaging, Medical School, University of Western Australia, Crawley, WA, Australia}

\begin{abstract}
Monte Carlo (MC) simulation is widely regarded as the most accurate method of patient-specific dose calculation in external beam radiation therapy (EBRT), but the large number of particle histories it requires makes it computationally expensive. Because each candidate treatment plan is conventionally simulated and assessed independently, searching over many plans is costly. We formulate EBRT treatment planning as a combinatorial optimisation problem over discretised beam parameters, which makes it amenable to quantum search techniques, and apply the non-variational quantum walk-based optimisation algorithm (NV-QWOA) to it. As a proof of concept, we compute dose distributions for 1000 single-beam plans in a two-dimensional phantom by MC simulation, assign each plan a scalar quality, and numerically simulate the action of the NV-QWOA on the resulting solution space. The algorithm amplifies the measurement probabilities of optimal and near-optimal plans relative to the uniform superposition. These results indicate that the NV-QWOA is a promising approach to combinatorial optimisation in medical physics and provide a basis for studies of larger and more clinically realistic problems.
\end{abstract}

\maketitle

\section{Introduction}

External beam radiation therapy (EBRT) delivers high-energy photon or electron beams, generated by a medical linear accelerator (LINAC), to a defined tumour volume within the patient. Photons penetrate deeply and are attenuated approximately exponentially, with Compton scattering the dominant interaction, whereas electrons have a finite range and are used to treat superficial lesions. The absorbed-dose distribution depends strongly on beam energy, depth, and tissue composition, and on scattering at boundaries between heterogeneous media \cite{bezak2021johns}. The objective of EBRT is to deliver a prescribed dose to the tumour while sparing the surrounding healthy tissue, which requires knowledge of beam quality, depth--dose characteristics, and tissue interaction coefficients. Dosimetric calibration is based on cavity theory and uses stopping-power ratios and mass energy-absorption coefficients to relate detector readings to absorbed dose in tissue \cite{andreo2018monte}. In clinical practice, computed tomography (CT) provides voxelised anatomical data for planning, and multi-leaf collimators (MLCs), wedges, and jaws shape the beam. Intensity-modulated and image-guided radiotherapy further improve precision by dynamically controlling the beam fluence and geometry \cite{liang2020general,Ma2019}.

Monte Carlo (MC) simulation, which estimates physical quantities by repeated random sampling from probability density functions \cite{harrison2010introduction}, is central to both EBRT research and treatment planning. Accurate dose calculation requires a model of the beam, including its energy spectrum, angular distribution, and spatial fluence, followed by simulation of its scattering and absorption in tissues of varying density and composition.

Although MC simulation provides the most accurate framework for EBRT dose calculation, its direct use in treatment-plan optimisation is limited by the trade-off between statistical accuracy and calculation time \cite{fielding2023monte}. Clinically acceptable statistical uncertainty typically requires $10^{7}$--$10^{9}$ particle histories per simulation, so that exhaustive search of a high-dimensional parameter space is computationally infeasible. Classical MC-based optimisation instead relies on manual, often machine- and patient-specific, parameter tuning rather than global search, which limits both its scalability and the number of configurations that can be tested \cite{crowe2011development}. These limitations motivate alternative methods for searching large treatment-plan parameter spaces.

EBRT treatment planning can be posed as a combinatorial optimisation problem in which integer variables characterise the beam incident on a computational patient phantom, and the objective function quantifies the dose delivered to the target and to surrounding organs at risk. The non-variational quantum walk-based optimisation algorithm (NV-QWOA) \cite{bennett2024NVQWOA,bennett2024analysis} is a quantum algorithm applicable to a wide range of such problems, including those with binary, integer, or permutation-based variables. It repeatedly applies two unitaries: a phase-separation operator, which encodes objective-function values as state-dependent phase shifts, and a continuous-time quantum walk (CTQW), which mixes the phase-shifted amplitudes over a problem-specific graph. Under repeated iteration, interference increases the probability amplitudes of optimal and near-optimal solutions, and hence the likelihood of measuring them. The NV-QWOA has been benchmarked on the weighted MaxCut problem \cite{bennett2026benchmarking} and applied to the quadratic assignment \cite{freeland2026qap} and closest string \cite{rossdeutscher2026closest} problems. Related quantum walk-based algorithms have been developed for capacitated vehicle routing \cite{matwiejew2026cvrp}, lattice protein folding \cite{xu2026twostage}, and two-stage stochastic optimisation \cite{matwiejew2026qasco}.

The aim of this work is to map EBRT treatment planning onto the NV-QWOA framework and to assess how effectively the algorithm amplifies high-quality plans. Each feasible beam configuration is represented by a computational basis state. We simulate a representative set of configurations in a computational phantom, derive a scalar quality from each MC dose distribution, and store these values in a quality vector that defines the phase-separation operator. The mixing operator is a CTQW on an integer mixing graph that connects neighbouring configurations. We compare the NV-QWOA with a Grover-type amplitude-amplification scheme applied to the same objective-function data.

The paper is organised as follows. Section~\ref{sec: MC review} reviews the mathematical models underlying MC simulation of EBRT and dose calculation. Section~\ref{sec: quantum algorithms} introduces the NV-QWOA. Section~\ref{sec: quantum EBRT} describes the objective function, the MC simulations, and the solution space. Results are presented in Sec.~\ref{sec: results}, and conclusions in Sec.~\ref{sec: conclusion}.

\section{Monte Carlo simulation of EBRT and dose calculation}
\label{sec: MC review}

\subsection{Mathematical models}

We first review the models that describe the patient geometry, the transport of photons and secondary particles, and the conversion of deposited energy to absorbed dose.
A planning CT scan provides a volumetric map of x-ray attenuation in Hounsfield units (HU), discretised into voxels $(i,j,k)$. Each voxel is assigned a physical mass or electron density $\rho_{ijk}$ and a material class with defined elemental composition and mean excitation energy $I$ \cite{seco2013monte,andreo2018monte}.

A scanner-specific calibration curve, derived from measurements of known materials, converts HU to physical density $\rho$ (g\,cm$^{-3}$) or relative electron density \cite{Schneider_1996}. Voxels are then grouped into discrete tissue classes (e.g., lung, adipose, soft tissue, and bone), whose composition and $I$ value determine the photon interaction cross sections and charged-particle stopping powers. The resulting voxelised phantom defines the patient geometry for radiation transport and dose calculation \cite{crowe2011development}.

A photon history begins by sampling the initial energy, either from an analytical distribution, such as a gamma distribution, or directly from experimental or simulated data. The distance to the first interaction is governed by the linear attenuation coefficient $\mu(E)$. The Beer--Lambert law gives the attenuation of the primary beam with depth $x$,
\begin{equation}
    \label{eq:beer}
    I(x,E) = I_0(E)\,e^{-\mu(E)\,x},
\end{equation}
where
\begin{equation}
    \mu(E)=\mu_{\rm pe}(E)+\mu_{\rm C}(E)+\mu_{\rm pp}(E)
\end{equation}
is the sum of the partial coefficients for photoelectric absorption, Compton scattering, and pair production, respectively. After a Compton event, the photon's direction and energy are updated and transport continues. After photoelectric absorption or pair production, the photon history is terminated and the appropriate secondary particles are created.

Compton scattering is the dominant interaction for high-energy photons in tissue. The energy of the scattered photon follows from relativistic two-body kinematics,
\begin{equation}
    \label{eq:compton-energy}
    E' = \frac{E}{1+\displaystyle\frac{E}{m_ec^2}(1-\cos\theta)},
\end{equation}
and the polar angle $\theta$ is sampled from the Klein--Nishina (KN) differential cross section for scattering from free electrons \cite{Krajewska_2015},
\begin{equation}
    \label{eq:klein-nishina}
    \frac{d\sigma_{\rm KN}}{d\Omega} = \frac{r_0^2}{2}\left(\frac{E'}{E}\right)^{2}\left(\frac{E'}{E}+\frac{E}{E'}-\sin^2\theta\right),
\end{equation}
where $r_0$ is the classical electron radius and $E'$ is given by Eq.~\eqref{eq:compton-energy}. The recoil electron deposits its energy locally as it is transported \cite{seco2013monte}.

\label{sec: secondary scattering}

Electrons and positrons ($e^{\pm}$) set in motion by photon interactions undergo numerous elastic and inelastic collisions. Their transport is characterised by angular deflection through multiple Coulomb scattering and by continuous energy loss, described by a restricted electronic stopping power.

The angular distribution of a charged particle results from successive elastic deflections by atomic nuclei and electrons. In the Goudsmit--Saunderson formalism \cite{goudsmit1940multiple}, the angular probability density $P(\mu;s)$ after a path length $s$ in a homogeneous medium is expressed as the Legendre expansion
\begin{equation}
  P(\mu;s)
  = \frac{1}{2}
    \sum_{\ell=0}^{\infty}(2\ell+1)\,
    e^{-\nu_\ell(s)} P_\ell(\mu),
  \label{eq:GS-expansion}
\end{equation}
where $\mu = \cos\theta$ here denotes the direction cosine rather than the attenuation coefficient, $P_\ell(\mu)$ are the Legendre polynomials, and
\begin{equation}
  \nu_\ell(s)
  = n_{\rm a} s
    \int_0^{\pi} [1-P_\ell(\cos\theta)]\,
    \frac{d\sigma(E,\theta)}{d\Omega}\,
    2\pi\sin\theta\,d\theta
  \label{eq:GS-nu}
\end{equation}
determines the attenuation of the $\ell$th angular moment. Here $n_{\rm a}$ is the atomic number density and $d\sigma/d\Omega$ is the differential elastic scattering cross section at energy $E$. The first moment gives the mean cosine of the scattering angle, $\langle \cos\theta \rangle = e^{-\nu_1(s)}$.

Electrons also lose kinetic energy through inelastic collisions with atomic electrons. When only energy transfers below a threshold $\Delta$ are treated as continuous losses, the corresponding restricted electronic stopping power \cite{spencer1955theory} is
\begin{equation}
  S_{\rm el}(E,\Delta)
  = n_{\rm a}\int_{0}^{\Delta} W\,\frac{d\sigma(E,W)}{dW}\,dW,
  \label{eq:restricted-stopping}
\end{equation}
where $W$ is the energy transferred to the secondary electron and $d\sigma/dW$ is the differential inelastic cross section per atom. The ratio of absorbed doses in a medium and a detector material is described by the Spencer--Attix restricted stopping-power ratio \cite{andreo2018monte},
\begin{widetext}
\begin{equation}
  s^{\rm SA}_{\rm med,det}(\Delta)
  =
  \frac{\displaystyle
  \int_{\Delta}^{E_{\max}}
  \!\!\Phi^{\rm tot}_E(E)
  \left(\frac{S_{\rm el}(E,\Delta)}{\rho}\right)_{\!\rm med}
  dE
  +
  \Phi^{\rm tot}_E(\Delta)
  \left(\frac{S_{\rm el}(\Delta)}{\rho}\right)_{\!\rm med}\Delta}
  {\displaystyle
  \int_{\Delta}^{E_{\max}}
  \!\!\Phi^{\rm tot}_E(E)
  \left(\frac{S_{\rm el}(E,\Delta)}{\rho}\right)_{\!\rm det}
  dE
  +
  \Phi^{\rm tot}_E(\Delta)
  \left(\frac{S_{\rm el}(\Delta)}{\rho}\right)_{\!\rm det}\Delta}
  ,
  \label{eq:SA-ratio}
\end{equation}
\end{widetext}
where $\Phi^{\rm tot}_E(E)$ is the total charged-particle fluence spectrum, $\rho$ is the material density, and $\Delta$ is the cutoff energy separating continuous from discrete losses. The second term in the numerator and denominator is the track-end correction for electrons slowing below $\Delta$.

The mean rate of continuous energy loss along the path is
\begin{equation}
  \frac{dE}{ds} = -S_{\rm el}(E,\Delta) - S_{\rm rad}(E),
  \label{eq:energy-balance}
\end{equation}
where $S_{\rm rad}(E)$ is the radiative (bremsstrahlung) stopping power. Integrating Eq.~\eqref{eq:energy-balance} along the path gives the total energy lost.

The absorbed dose to the medium, $D_{\rm med}$, is the energy imparted per unit mass (1~Gy = 1~J\,kg$^{-1}$). Under charged-particle equilibrium (CPE), secondary electrons can be treated as depositing their kinetic energy in the region in which they are set in motion. The photon fluence spectrum $\Phi_\gamma(k)$, where $k$ is the photon energy, is then related to the absorbed dose through the mass energy-absorption coefficient $(\mu_{\rm en}/\rho)_{\rm med}$ \cite{andreo2018monte},
\begin{equation}
    \label{eq:fluence-to-dose}
    D_{\text{med}}^{\text{CPE}} = \int_0^{k_{\max}} k\,\Phi_\gamma(k)\, \left(\frac{\mu_{\rm en}(k)}{\rho}\right)_{\rm med}\,dk .
\end{equation}
Similarly, when the secondary ($\delta$-ray) electrons are themselves in equilibrium, the charged-particle fluence spectrum $\Phi_E(E)$ is related to the dose through the mass electronic stopping power $S_{\text{el}}/\rho$,
\begin{equation}
    D_{\text{med}}
  = \int_0^{E_{\max}} \Phi_E(E)\,
     \left(\frac{S_{\text{el}}(E)}{\rho}\right)_{\text{med}}
     \, dE.
\end{equation}

The collision kerma $K_{\rm col}$ is the kinetic energy transferred from photons to charged particles per unit mass, excluding the fraction subsequently lost to radiation,
\begin{equation}
    \label{eq:kerma}
    K_{\rm col} = \int_0^{k_{\max}} k\,\Phi_\gamma(k)\, \left(\frac{\mu_{\rm tr}(k)}{\rho}\right)_{\rm med}\, \left[1-g(k)\right]\,dk,
\end{equation}
where $\mu_{\rm tr}/\rho$ is the mass energy-transfer coefficient and $g(k)$ is the fraction of the transferred energy lost to bremsstrahlung, so that
\begin{equation}
    \frac{\mu_{\rm en}}{\rho} = (1-g)\, \frac{\mu_{\rm tr}}{\rho} .
\end{equation}
Under CPE, $D_{\rm med}\approx K_{\rm col}$. Where CPE fails, as in build-up regions, near interfaces, and in small fields, $D_{\rm med}$ must be determined by explicitly scoring the energy deposited in each voxel.

Analytical dose engines used in treatment planning express the absorbed dose as a convolution of the total energy released per unit mass (TERMA) with a spatial energy-transport kernel \cite{de2021dose}. For a photon energy-fluence spectrum $\psi_E(\mathbf r)$, the TERMA is
\begin{equation}
  T(\mathbf r)=\int T_E(\mathbf r)\,dE, \qquad
  T_E(\mathbf r)=\frac{\mu(\mathbf r,E)}{\rho(\mathbf r)}\,\psi_E(\mathbf r),
\end{equation}
and in a homogeneous medium the dose is
\begin{equation}
  D(\mathbf r)=\!\int\!\!\int T_E(\mathbf s)\,
  h(\mathbf r-\mathbf s,E)\,d\mathbf s\,dE,
\end{equation}
where the dose-spread kernel $h(\mathbf r-\mathbf s,E)$ represents the transport and deposition of energy by scattered photons and secondary electrons. In heterogeneous tissue, translation invariance is lost and a density-scaled superposition is used,
\begin{equation}
  D(\mathbf r)=\frac{1}{\rho(\mathbf r)}
  \!\int\!\!\int T_E(\mathbf s)\,\rho(\mathbf s)\,
  k(\mathbf r,\mathbf s,E)\,d\mathbf s\,dE,
\end{equation}
where the position-dependent kernel $k(\mathbf r,\mathbf s,E)$ accounts for material-specific scattering and attenuation. Pencil-beam and collapsed-cone algorithms approximate these integrals by ray-traced scaling, which reduces the computation time to a clinically practical level while retaining reasonable accuracy in heterogeneous geometries.

\subsection{Monte Carlo simulation of EBRT}
\label{sec: MC sims EBRT}

MC simulation solves the radiation-transport problem stochastically by sampling the random paths and interactions of photons and secondary electrons in the patient model. Following \citet{bezak2021johns}, the estimation of any quantity of interest $\epsilon$, such as the dose at a point in the phantom, consists of two stages: (i) a collection of particle histories is generated by a random walk, and (ii) $\epsilon$ is estimated by scoring the contribution of each event.

\begin{figure*}
    \centering
    \includegraphics[width=\linewidth]{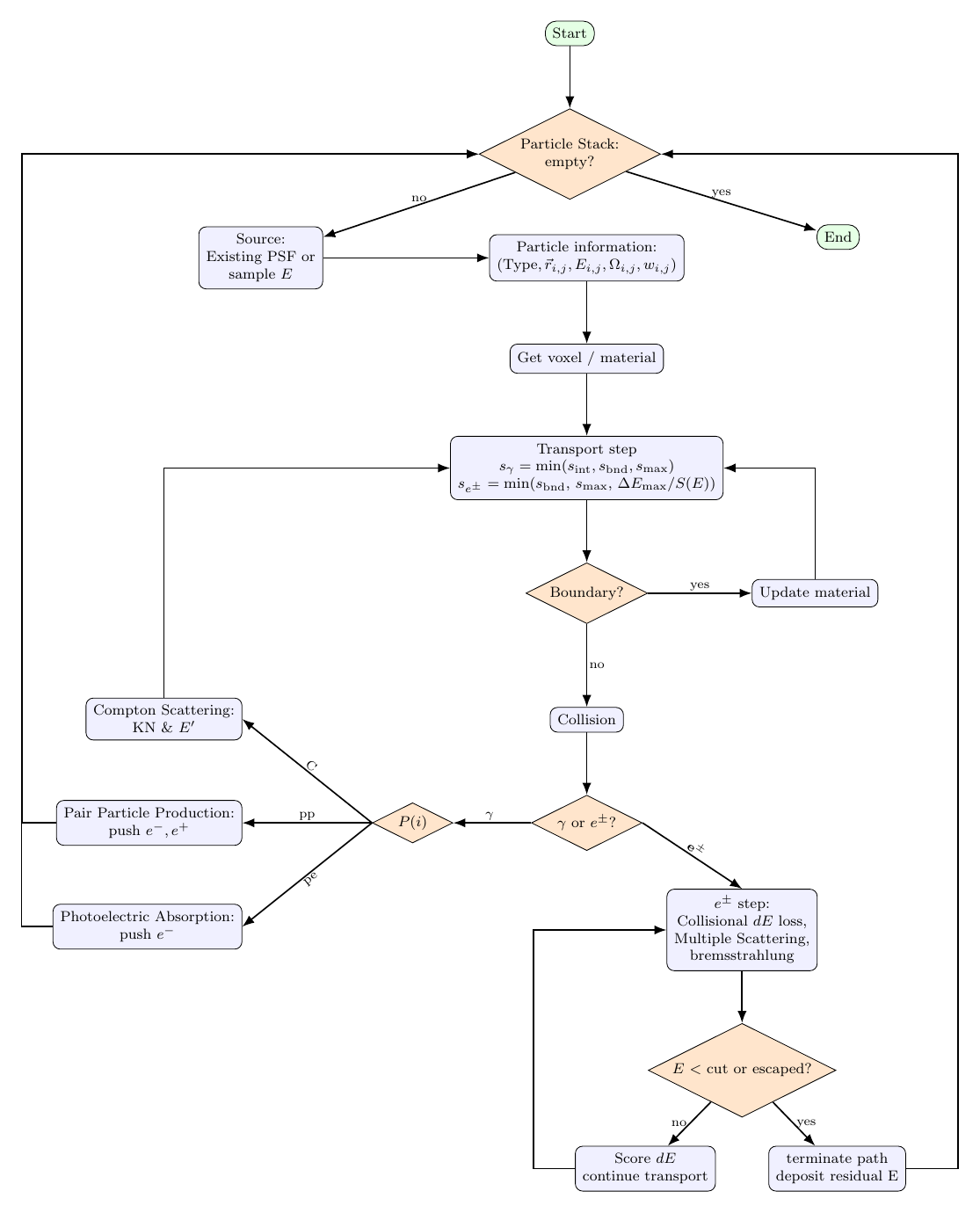}
    \caption{Flow chart of Monte Carlo radiation transport in a two-dimensional patient phantom.}
    \label{fig: MC flow chart}
\end{figure*}

Consider histories $i=1,\dots,I$, each with collisions $j=0,\dots,J$, where $j=0$ denotes the source particle. Let the score function $S_{\epsilon}(\mathbf r_{ij},E_{ij},\boldsymbol\Omega_{ij})$ be the contribution to $\epsilon$ of the $j$th collision in the $i$th history. The MC estimator is
\begin{equation}
  \hat \epsilon = \frac{1}{I}\sum_{i=1}^{I}\sum_{j=0}^{J}
  S_{\epsilon}\!\bigl(\mathbf r_{ij},E_{ij},\boldsymbol\Omega_{ij}\bigr),
  \label{eq:MC-estimator}
\end{equation}
which converges to $\epsilon$ as the number of histories becomes large.

Stage (i) begins with a stack of photons emitted from the LINAC head. If the LINAC head and MLCs have previously been modelled or measured, initial photon energies are drawn from the spectral distribution in a phase-space file (PSF). Each particle is then transported in three steps, with a fourth when secondary charged particles are set in motion \cite{bezak2021johns}.

\emph{Step~1: Source.} The initial coordinates, energy, and direction of the $i$th particle, $(\mathbf r_{i0},E_{i0},\boldsymbol\Omega_{i0})$, and its statistical weight $w_{i0}$ are selected.

\emph{Step~2: Transport.} A flight distance is sampled from the total macroscopic cross section, and the particle is moved to its next potential collision site. If this site lies in a different medium, the particle is moved into that medium and a new cross section is obtained. If it lies outside the geometry, the particle has escaped and its history is terminated. The step lengths of photons and of electrons or positrons are, respectively,
\begin{equation}
  s_{\gamma} = \min(s_{\rm int},\, s_{\rm bnd},\, s_{\max}),
  \label{eq:transport-step}
\end{equation}
\begin{equation}
  s_{e^\pm} = \min\!\left[s_{\rm bnd},\, s_{\max},\, \Delta E_{\max} / {S(E)}\right],
  \label{eq:electron-step}
\end{equation}
where $s_{\rm int}$ is the sampled distance to the next interaction, $s_{\rm bnd}$ is the distance to the next material boundary, and $s_{\max}$ is the maximum allowed step length. For electrons and positrons, the final term ensures that no more than a specified fraction of the kinetic energy, $\Delta E_{\max}$, is lost in a single step, where $S(E)$ is the total stopping power of the medium.

The photon free path is exponentially distributed and is sampled as
\begin{equation}
  s_{\rm int} = -\frac{\ln\xi}{\mu(E)},
  \label{eq:freepath-sample}
\end{equation}
where $\xi\in(0,1)$ is a uniform random deviate. Equation~\eqref{eq:freepath-sample} is obtained by inverting the Beer--Lambert law, Eq.~\eqref{eq:beer}.

\emph{Step~3: Collision.} The photon interaction type is chosen with probability
\begin{equation}
  \label{eq:chanprob}
  P(c\,|\,E) = \frac{\mu_c(E)}{\mu(E)},
  \qquad c\in\{\text{pe},\text{C},\text{pp}\}.
\end{equation}
For Compton scattering, the outgoing photon energy and direction are determined from Eqs.~\eqref{eq:compton-energy} and \eqref{eq:klein-nishina}; photoelectric absorption and pair production terminate the photon and create secondary charged particles. The particle weight is updated by the ratio of the scattering cross section $\Sigma_S$ to the total cross section $\Sigma_T$,
\begin{equation}
    w_{i1}=\frac{\Sigma_S}{\Sigma_T}w_{i0},
\end{equation}
which is the probability that the collision is not an absorption event. If the weight falls below a region's energy-dependent threshold, Russian roulette may be used to terminate low-weight particles while conserving the mean weight. Surviving particles return to step~2 with updated phase-space coordinates until their histories terminate.

\emph{Step~4: Secondary particles.} Secondary electrons and positrons are transported by the same random walk, with electron cross sections replacing photon cross sections. Their transport is governed by elastic Coulomb scattering, inelastic collisions, and radiative losses, and is treated by the condensed-history method, in which many small-angle deflections and continuous energy losses are aggregated over a finite step length. Discrete high-energy events, such as bremsstrahlung emission above the cutoff $\Delta$, are sampled explicitly. When the energy of a particle falls below a cutoff, its residual energy is deposited in the current voxel.

Figure~\ref{fig: MC flow chart} summarises this procedure in two dimensions; the extension to three dimensions requires additional distance and free-path calculations.

In stage (ii), the recorded histories are used to evaluate $\epsilon$, here the absorbed dose. For a voxel $v$ of volume $V_v$, density $\rho_v$, and mass $m_v=\rho_v V_v$, the dose is
\begin{equation}
  D_v = \frac{\Delta E_v}{m_v},
  \qquad
  \Delta E_v = \sum_{\text{steps in }v} \varepsilon_{ij},
  \label{eq:voxel_dose}
\end{equation}
where $\varepsilon_{ij}$ is the energy deposited in the voxel by the $j$th step of the $i$th history. In the notation of Eq.~\eqref{eq:MC-estimator}, $\epsilon = D_v$, and the score function is $S_{\epsilon} = \varepsilon_{ij}/m_v$ for steps in voxel $v$ and zero otherwise, up to normalisation by the number of histories. Evaluating $D_v$ for every voxel gives the absorbed-dose distribution in the phantom.

\section{Quantum algorithms}
\label{sec: quantum algorithms}

Quantum algorithms exploit superposition, entanglement, and interference to solve certain problems more efficiently than the best known classical algorithms. Prominent examples are Shor's factoring algorithm \cite{Shor_1997} and Grover's search algorithm \cite{grover1996fast}. For unstructured search over $N$ states, Grover's algorithm requires $\mathcal{O}(\sqrt{N})$ oracle queries, compared with $\mathcal{O}(N)$ classically. It alternates an oracle, which marks the target states, with a diffusion operator, which inverts the probability amplitudes about their mean, and thereby amplifies the probability of measuring a marked state. For $M$ marked states, the probability of measuring any particular marked state after $p$ iterations is \cite{biron1998generalizedgroversearchalgorithm, Boyer1998tightbounds, Matwiejew2023quantumoptimisation}
\begin{equation}
    P(p, M, N) = \frac{1}{M} \sin^2 \left[ 2 \arcsin \left( \sqrt{\frac{M}{N}}  \right) \left( p + \frac{1}{2}\right)  \right].
    \label{eq: grover}
\end{equation}

\subsection{Combinatorial optimisation}
\label{sec:combinatorial-optimisation}

A combinatorial optimisation problem seeks the element of a finite set $S$ of $N = |S|$ feasible solutions that optimises an objective function $f : S \to \mathbb{R}$. Each solution is a vector of $n$ decision variables, $\mathbf{x} = (x_1, x_2, \ldots, x_n)$ with $x_j \in \{0,1,\ldots,k-1\}$. Depending on the problem class, $S$ may be the full space of $N = k^n$ configurations or a structured subset, such as the $N=n!$ permutations obtained when $k=n$ and no value is repeated. For a maximisation problem, the task is to find
\begin{equation}
    \mathbf{x}^\star = \arg\max_{\mathbf{x} \in S} f(\mathbf{x}),
\end{equation}
with $\arg\min$ replacing $\arg\max$ for minimisation. Examples include the travelling salesman, maximum-cut, graph-colouring, and knapsack problems. Many problems of practical interest are NP-hard: no polynomial-time algorithm is known that guarantees an exact solution. This difficulty has motivated the development of heuristic, probabilistic, and quantum methods for finding near-optimal solutions.

\subsection{Variational quantum algorithms}
\label{sec: VQAs and QAOA}

Variational quantum algorithms (VQAs) use a parametrised quantum circuit to prepare a trial state whose quality is estimated by repeated sampling. A classical optimiser updates the parameters to optimise an expectation value or a risk-adjusted metric such as the conditional value-at-risk \cite{Barkoutsos2020improving}. The canonical VQA for combinatorial optimisation is the quantum approximate optimisation algorithm (QAOA) \cite{farhi2014}. For an objective function $C(z)=\sum_{\alpha=1}^{m}C_\alpha(z)$ on bit strings $z$ of length $n$, QAOA prepares the depth-$p$ state
\begin{equation}
    |\vec\gamma,\vec\beta\rangle
    = \prod_{l=1}^{p} e^{-i\beta_l B}\, e^{-i\gamma_l C}\, |s\rangle ,
    \qquad B = \sum_{j=1}^{n} \sigma^x_j ,
\end{equation}
where factors with larger $l$ act later, $C$ is treated as a diagonal operator in the computational basis, and $|s\rangle$ is the uniform superposition over all bit strings. The $2p$ parameters $(\vec\gamma,\vec\beta)$ are varied to maximise $\langle\vec\gamma,\vec\beta|C|\vec\gamma,\vec\beta\rangle$.

VQAs face significant limitations. The optimisation landscape often contains barren plateaus, in which gradients vanish exponentially with the number of qubits \cite{mcclean2018barren}; performance depends strongly on parameter initialisation; and no general theory exists for constructing an ansatz that is both expressive and trainable. These difficulties restrict the scalability of QAOA and other VQAs, particularly for problems that require deep circuits or large configuration spaces, and motivate research into more robust variational frameworks and alternative parameter-setting strategies.

\subsection{Non-variational quantum walk-based optimisation algorithm}
\label{sec:nvqwoa}

The NV-QWOA \cite{bennett2024NVQWOA, bennett2024analysis} amplifies the measurement probabilities of optimal and near-optimal solutions through a designed interference process. All phase and mixing parameters are generated from three hyperparameters, $\gamma$, $t$, and $\beta$, which are fixed before the algorithm is executed; the algorithm is non-variational in the sense that no parameters are updated during its execution.

For the solution space
\begin{equation}
    S = \{\mathbf{x}=(x_1,\dots,x_n): x_j\in\{0,\dots,k-1\}\}
\end{equation}
containing $N = k^n$ feasible configurations, each solution is encoded in the computational basis as
\begin{equation}
|\mathbf{x}\rangle = \bigotimes_{j=1}^n |x_j\rangle ,
\end{equation}
and the algorithm is initialised in the uniform superposition
\begin{equation}
|s\rangle = \frac{1}{\sqrt{N}} \sum_{\mathbf{x}\in S} |\mathbf{x}\rangle .
\end{equation}

The algorithm alternates a phase-separation unitary and a mixing unitary. The phase-separation unitary is
\begin{equation}
U_Q(\gamma) = e^{-i\gamma Q},
\end{equation}
where the diagonal operator $Q$ satisfies $Q|\mathbf{x}\rangle = f(\mathbf{x})|\mathbf{x}\rangle$. Each solution state therefore acquires a phase proportional to its objective-function value,
\begin{equation}
U_Q(\gamma)\,|\mathbf{x}\rangle = e^{-i\gamma f(\mathbf{x})}|\mathbf{x}\rangle .
\end{equation}
The mixing unitary is a CTQW,
\begin{equation}
\label{eq: mixing U}
U_M(t) = e^{-itA},
\end{equation}
where $A$ is the adjacency matrix of a problem-specific graph whose vertices are the feasible solutions and whose edges connect nearest neighbours, i.e., solutions separated by unit Hamming distance. The graph is chosen so that the CTQW distributes probability amplitude with distance-dependent phases that can be compensated by the phase-separation unitary \cite{bennett2024NVQWOA}.

After $p$ iterations, the amplified state is
\begin{equation}
|\gamma,t,\beta\rangle =
\left[
\prod_{i=0}^{p-1}
U_M(t_i)\,
U_Q\!\left(\frac{\pm\gamma_i}{\sigma}\right)
\right]
|s\rangle ,
\end{equation}
where factors with larger $i$ act later, the sign selects maximisation or minimisation, and $\sigma$ is the standard deviation of the objective-function values. The phase and mixing parameters follow the linear schedules
\begin{equation}
    \gamma_i = \left[\beta + (1-\beta)\frac{i}{p-1}\right]\gamma
\end{equation}
and
\begin{equation}
    t_i = \left[1 - (1-\beta)\frac{i}{p-1}\right]t,
\end{equation}
with $\gamma,t>0$ and $0<\beta<1$, so that the phase separation strengthens and the mixing weakens as the algorithm proceeds. Measurement in the computational basis yields solution $\mathbf{x}$ with probability
\begin{equation}
P_{\gamma,t,\beta}(\mathbf{x}) = \left|\braket{\mathbf{x}}{\gamma,t,\beta}\right|^2 .
\end{equation}
Repeated preparation and measurement of this state then yields optimal or near-optimal solutions with increased probability.

The hyperparameters may be tuned classically, before the algorithm is executed, by optimising the expectation value of the objective function over the output distribution \cite{Barkoutsos2020improving},
\begin{equation}
(\gamma^\star,t^\star,\beta^\star)
=
\arg\max_{\gamma,t,\beta}
\;
\alpha
\sum_{\mathbf{x}\in S} f(\mathbf{x})\,P_{\gamma,t,\beta}(\mathbf{x}),
\label{eq:EV_tuning}
\end{equation}
where $\alpha=+1$ for maximisation and $\alpha=-1$ for minimisation. The tuned values are problem dependent and are determined once for a given problem class. \citet{bennett2024analysis} use the initial values
\begin{equation}
   (\gamma,t,\beta) = \left(1.0,\, 0.1,\, 1/p\right).
   \label{eq: initial params}
\end{equation}

\label{subsec:integer_mixer}

For non-binary decision variables $x_j\in\{0, 1, \ldots,k-1\}$ with $k>2$, the natural neighbourhood structure is the Hamming graph $H(n,k)$, in which two vertices are adjacent when they differ in exactly one coordinate, so that each vertex has degree $n(k-1)$. The CTQW on this graph is known as the integer mixer \cite{bennett2024NVQWOA,bennett2024analysis}.

Relative to any $\mathbf{u}\in S$, the graph decomposes into distance layers
\begin{equation}
    h_{\mathbf{u}} = \{\mathbf{x} \in S : \mathrm{dist}(\mathbf{x},\mathbf{u})=h\},
    \qquad h=0,1,\ldots,n.
\end{equation}
For sufficiently small $t$, and up to a global phase, the mixing unitary satisfies
\begin{equation}
    U_M(t)\,|\mathbf{u}\rangle
    =
    \sum_{h=0}^{n}
        e^{-ih\varphi(t)}
        \sum_{\mathbf{x}\in h_{\mathbf{u}}} r_{\mathbf{x}}(t)\,|\mathbf{x}\rangle ,
\end{equation}
where $r_{\mathbf{x}}(t)>0$ and $\varphi(t)\in(0,\pi)$ depend on the CTQW dynamics \cite{bennett2024NVQWOA}. Amplitude thus spreads from $\mathbf{u}$ with a phase proportional to distance, which provides the structured interference required for amplification.

Each decision variable is encoded in a subregister of $\lceil\log_2 k\rceil$ qubits (binary encoding) or $k$ qubits (one-hot encoding). The uniform superposition over all $k^n$ feasible states is the product state
\begin{equation}
    |s\rangle
    = |k\rangle^{\otimes n}
    = \frac{1}{\sqrt{k^{\,n}}}
      \sum_{\mathbf{x}\in S} |\mathbf{x}\rangle,
\end{equation}
where $|k\rangle$ denotes the uniform superposition over the $k$ valid basis states of a subregister. The adjacency matrix of the Hamming graph is
\begin{equation}
\label{eq: A matrix}
    A = \sum_{j=1}^n
        \mathbb{1}^{\otimes (j-1)} \otimes K_k \otimes \mathbb{1}^{\otimes (n-j)},
\end{equation}
where $K_k = k|k\rangle\!\langle k| - \mathbb{1}$ is the adjacency matrix of the complete graph on $k$ vertices. Because the terms in Eq.~\eqref{eq: A matrix} commute, the mixing unitary factorises over the subregisters,
\begin{equation}
    U_M(t) = \left(e^{-itK_k}\right)^{\otimes n}
    = e^{int}
      \left[
        e^{-ikt}\,|k\rangle\!\langle k|
        + \left(\mathbb{1}-|k\rangle\!\langle k|\right)
      \right]^{\otimes n},
\end{equation}
where the global phase $e^{int}$ can be neglected. The integer mixer can therefore be implemented efficiently, one subregister at a time, and the diameter of the mixing graph grows only linearly with the number of variables.

\section{Quantum optimisation of EBRT treatment plans}
\label{sec: quantum EBRT}

\subsection{Objective function}

We define a scalar quality function $f(\mathbf{x})$ that rewards dose coverage of the target and penalises dose to a critical organ and to the surrounding normal tissue, defined as all tissue in the phantom outside the target and the critical organ. For each treatment plan $\mathbf{x}$, these quantities are obtained from an MC simulation of the incident photon beam and its interactions in the phantom.

Let $V_{95,\mathrm{T}}(\mathbf{x})$ denote the percentage of the target volume that receives at least $95\%$ of the prescription dose $D_{\mathrm{RX}}$, and let $D_{\mathrm{CO}}(\mathbf{x})$ and $D_{\mathrm{S}}(\mathbf{x})$ denote the total doses absorbed by the critical organ and by the surrounding normal tissue. Normalising the latter two by the tolerance limits $D^{\mathrm{tol}}_{\mathrm{CO}}$ and $D^{\mathrm{tol}}_{\mathrm{S}}$, we define the objective function, to be maximised, as
\begin{equation}
\label{eq:objective}
    f(\mathbf{x})
    = w_{\mathrm{T}} \, V_{95,\mathrm{T}}(\mathbf{x})
    - w_{\mathrm{CO}} \, \frac{D_{\mathrm{CO}}(\mathbf{x})}{D^{\mathrm{tol}}_{\mathrm{CO}}}
    - w_{\mathrm{S}} \, \frac{D_{\mathrm{S}}(\mathbf{x})}{D^{\mathrm{tol}}_{\mathrm{S}}} ,
\end{equation}
where the positive weights $w_{\mathrm{T}}$, $w_{\mathrm{CO}}$, and $w_{\mathrm{S}}$ set the relative importance of target coverage, critical-organ protection, and normal-tissue sparing. We use $w_{\mathrm{T}} =1.5$, $w_{\mathrm{CO}}= 1.0$, $w_{\mathrm{S}} =0.5$, $D^{\mathrm{tol}}_{\mathrm{CO}} = 20$~Gy, and $D^{\mathrm{tol}}_{\mathrm{S}} = 10$~Gy.

This objective function is deliberately generic, as befits a proof of concept. Clinical application would require structure-specific constraints, for example for the spinal cord, expressed through point, mean, and maximum doses rather than the organ-level dose used here.

\subsection{Monte Carlo simulation}

\begin{figure}
    \centering
    \includegraphics[width=\linewidth]{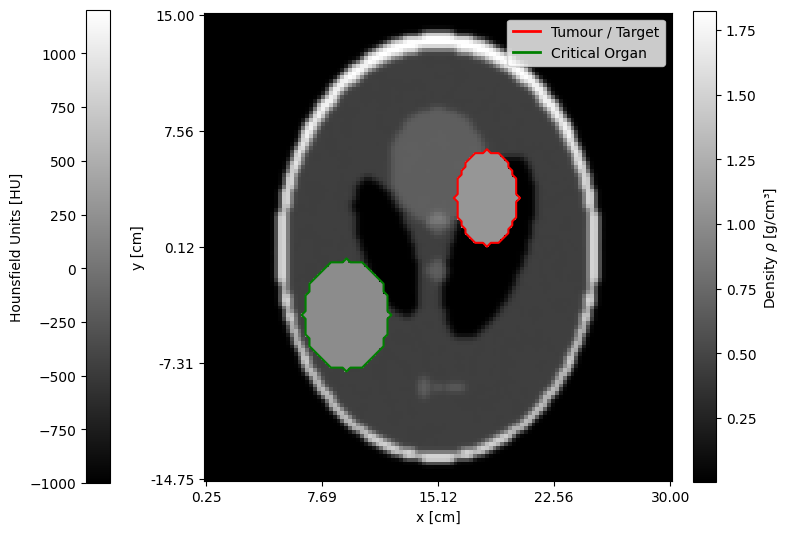}
    \caption{Voxelised Shepp--Logan phantom used for radiation transport, generated with \texttt{phantominator} \cite{mckibben2019phantominator}. The grey scale gives the Hounsfield units (left bar) and density $\rho$ (right bar). The target is outlined in red and the critical organ in green.}
    \label{fig: phantom}
\end{figure}

We use the two-dimensional Shepp--Logan phantom \cite{shepp_logan_1974}, which approximates the anatomical structure and x-ray attenuation of the human head by ten ellipses of varying density, generated with the \textsc{Python} package \texttt{phantominator} \cite{mckibben2019phantominator}. Figure~\ref{fig: phantom} shows the phantom together with the tumour (target) and critical-organ regions that enter Eq.~\eqref{eq:objective}.

Particles are transported as described in Sec.~\ref{sec: MC sims EBRT} and Fig.~\ref{fig: MC flow chart}. Each step $j$ in the history of the $i$th photon is recorded as
\begin{equation*}
    \left( \text{Photon}, \, x_j, \, y_j, \, \Omega_j, \, E_j, \, w_j  \right)_i .
\end{equation*}

\begin{figure*}
    \centering
    \begin{minipage}[c]{0.49\linewidth}
      \includegraphics[width=\linewidth]{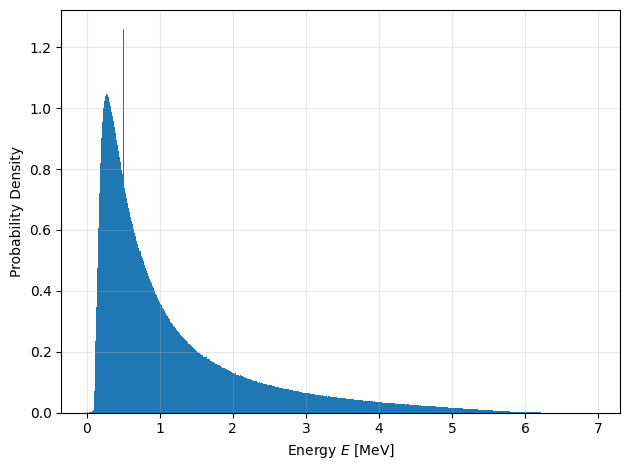}
    \end{minipage}%
    \hfill
    \begin{minipage}[c]{0.49\linewidth}
      \includegraphics[width=\linewidth]{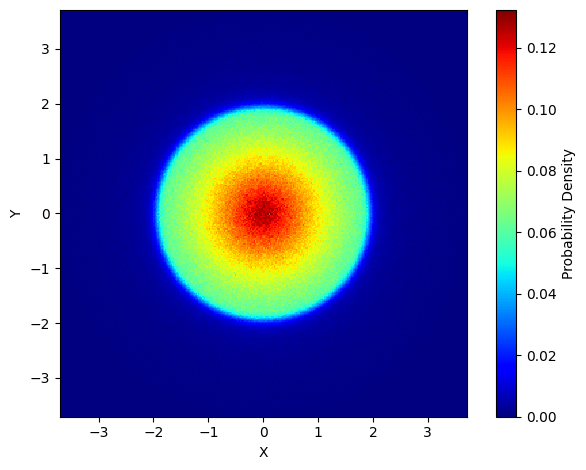}
      \centering
    \end{minipage}%
    \caption{Phase-space data used to model the incident beam \cite{JamesHarrisThesis}. Left: photon energy distribution. Right: normalised two-dimensional distribution of incident particle positions.}
    \label{fig: phase space}
\end{figure*}

The incident beam is modelled with phase-space data from Harris \cite{JamesHarrisThesis}, who developed a \textsc{GATE} MC model of a flattening-filter-free Varian iX linear accelerator. In that work, the mean energy, energy spread, and full width at half maximum of the incident electron beam were determined by comparing dose simulations with commissioning data. The photon phase space is recorded 233~mm from the top of the tungsten target. We sample the initial energy and position of each photon from the corresponding distributions, shown in Fig.~\ref{fig: phase space}, and scale the beam width by the parameter $\sigma_s$. The phase-space plane is assumed to coincide with the phantom surface at the beam entry point.

For Compton events, the scattering angle is sampled from Eq.~\eqref{eq:klein-nishina} and the energy of the scattered photon is calculated from Eq.~\eqref{eq:compton-energy}. A secondary electron is added to the particle stack after photoelectric absorption, or after a Compton event in which the deposited energy exceeds a threshold; pair production adds an electron and a positron. Each secondary particle is created at the interaction site with a randomly sampled direction, an energy determined by the interaction type, and a scaled weight, and is recorded as
\begin{equation*}
    \left( \text{Electron}, \, { }_{e}x_{j}, \, { }_{e}y_{j}, \, { }_{e}\Omega_{j}, \, { }_{e}E_{j}, \,  { }_{e}w_j  \right)_i.
\end{equation*}
Secondary particles are then transported with electron-specific interactions and continuous energy loss, as described by the restricted stopping power, Eq.~\eqref{eq:restricted-stopping}. We approximate the mass stopping power at kinetic energy $E_k$ by an analytic expression that reproduces the general behaviour of the ESTAR data \cite{ESTAR},
\begin{equation}
    S_{\mathrm{mass}}(E_k)=a_0+\frac{a_1}{E_k}+a_2 \ln E_k ,
\end{equation}
where $a_0$, $a_1$, and $a_2$ are constants. The linear stopping power is $S(E_k) = \rho\, S_{\mathrm{mass}}(E_k)$.

\begin{figure}
    \centering
    \includegraphics[width=0.8\linewidth]{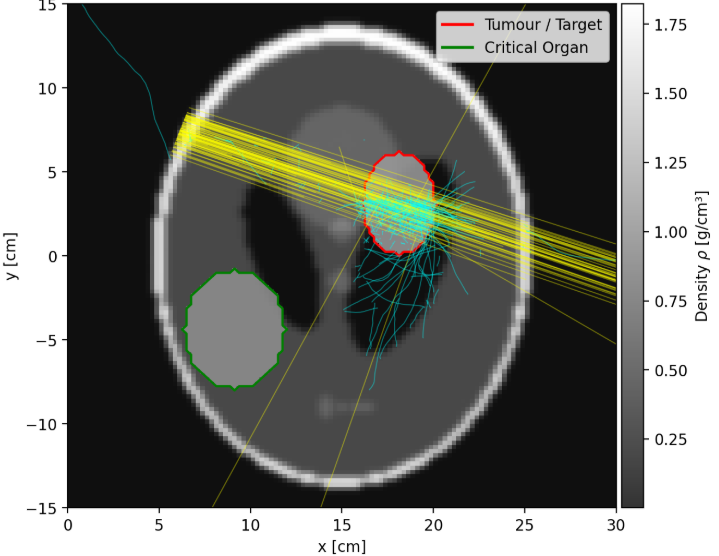}
    \caption{Selected particle histories in the phantom. Photon paths are shown in yellow and electron and positron paths in blue.}
    \label{fig: particle hist}
\end{figure}

The energy deposited in each transport step is recorded by voxel. Once all primary and secondary particles have been simulated, the dose in each voxel is calculated from Eq.~\eqref{eq:voxel_dose}, and the total dose to a region, such as the target or critical organ, is obtained by summing $D_v$ over its voxels. Figure~\ref{fig: particle hist} shows representative photon and electron paths.

With $n$ parameters, each taking $k$ values, evaluating the objective function over the full solution space requires $k^n$ beam simulations. This number grows exponentially with $n$; for example, $n=6$ and $k=10$ would require $10^6$ simulations. Because we evaluate $f(\mathbf{x})$ classically, we restrict the solution space to $n = 3$ and $k=10$. The solution vector is
\begin{equation}
    \mathbf{x} = \left[ (x_{\rm beam}, y_{\rm beam}), \theta_{\rm beam}, \sigma_s \right],
\end{equation}
in which the beam entry point $(x_{\rm beam}, y_{\rm beam})$ is treated as a single variable. Entry points lie on the outer ellipse of the phantom,
\begin{equation}
    \frac{(x_{\rm beam} - x_c)^2}{a^2} + \frac{(y_{\rm beam} -y_c)^2}{b^2} =1,
\end{equation}
with semiaxes $a = 10.25$~cm and $b=13.75$~cm and centre $(x_c,y_c) = (15.00, 0.00)$~cm. The beam angle relative to the $x$ axis, $\theta_{\rm beam}$, can in principle take values between $-\pi/2$ and $\pi/2$. To favour high-quality plans, we sample it within $3^{\circ}$ of the angle $\theta_{\rm centre}$ that directs the beam from the given entry point to the centre of the target, $\theta_{\rm beam} \in [\theta_{\rm centre} - 3^{\circ},\, \theta_{\rm centre} + 3^{\circ}]$. The beam width parameter is varied over $\sigma_s \in [0.5, 7.0]$~cm.

\subsection{Quality vector}

Most of the computational cost lies in the repeated evaluation of $f(\mathbf{x})$ to generate the quality vector $Q$, whose entries are the diagonal elements of the operator $Q$ in Sec.~\ref{sec:nvqwoa}. We therefore ran the simulations in parallel on the Setonix supercomputer at the Pawsey Supercomputing Research Centre \cite{setonix2023}.

\begin{figure*}
    \centering
    \includegraphics[width=0.99\linewidth]{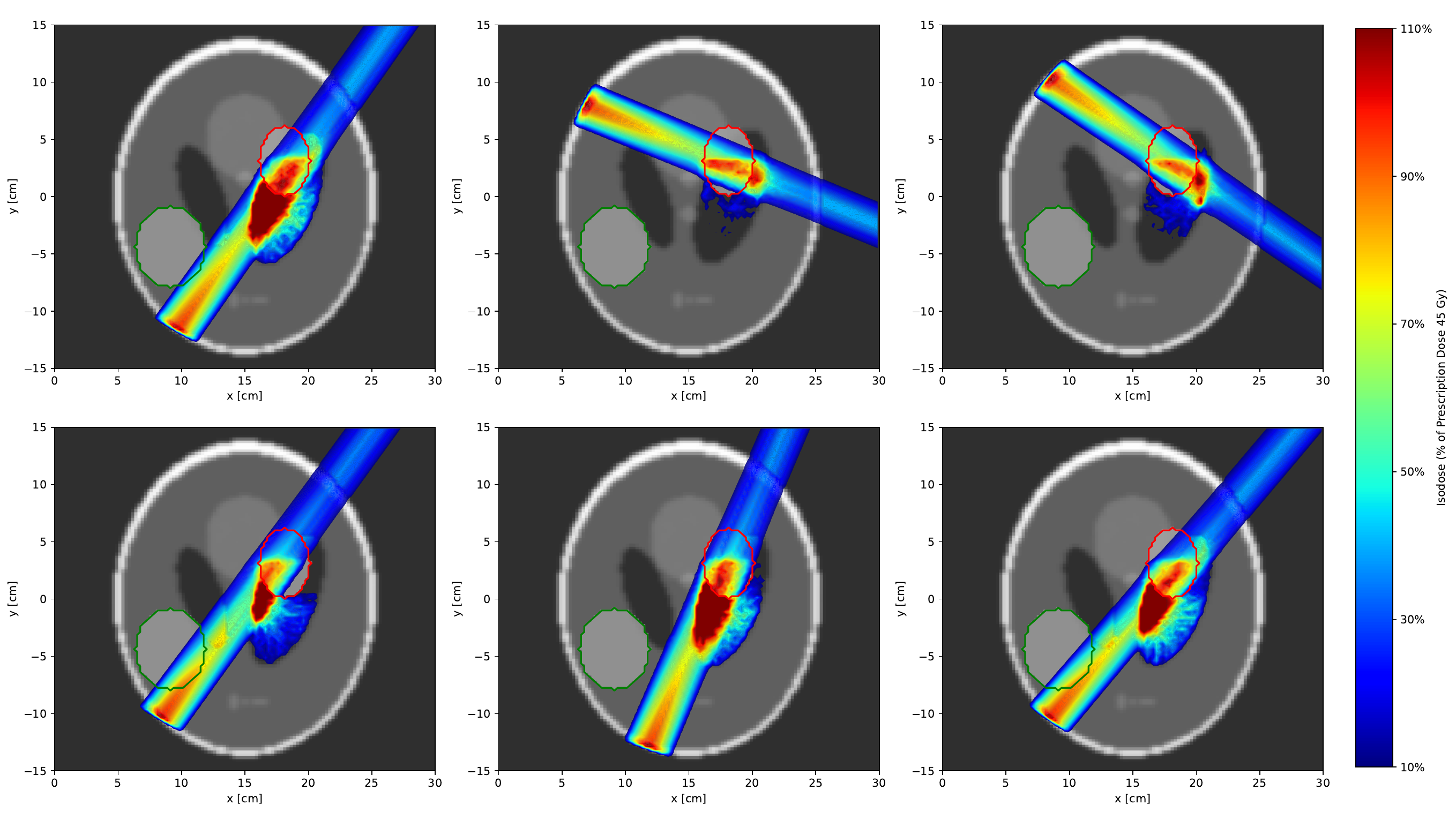}
    \caption{Isodose contours for six randomly selected treatment plans.}
    \label{fig: isodose grid}
\end{figure*}

Each of the $k^n=1000$ beam configurations is simulated with $10^5$ photon histories of weight $w = 10^6$, representing $10^{11}$ incident photons, to obtain realistic dose values. For each configuration, $f(\mathbf{x})$ is evaluated and stored as an entry in $Q$. The beam enters from the left of the phantom in every case. Figure~\ref{fig: isodose grid} shows isodose contours for six configurations. The dose distribution varies markedly between configurations, with high doses occurring in regions of low density.

\subsection{Bisection--Grover search}
\label{sec: bisection grover}

Grover's algorithm requires an oracle that identifies the marked states, whereas the maximum of $Q$ is not known in advance. For a fairer comparison with the NV-QWOA, we use a bisection method to search iteratively for the maximum of $Q$, which is the marked state. After each bisection step, two Grover iterations are applied, marking all $M$ states whose objective-function values exceed the bisection midpoint. $M$ decreases with each step until the true maximum, which corresponds to the optimal treatment plan, is found. The probability of measuring this state is thus amplified by a number of Grover iterations equal to twice the number of bisection steps. This procedure gives oracle access comparable to that of the NV-QWOA and is used as a benchmark in Sec.~\ref{sec: results}.

\section{Results and discussion}
\label{sec: results}

We apply the NV-QWOA of Sec.~\ref{sec:nvqwoa} to the quality vector $Q$ with $n=3$ and $k=10$. The adjacency matrix in Eq.~\eqref{eq: A matrix} defines the mixing unitary $U_M (t)$, and $Q$ defines the phase-separation unitary $U_Q(\gamma)$. The hyperparameter values are listed in Table~\ref{tab: hyperparam table}.

\begin{table*}
    \centering
    \begin{ruledtabular}
    \begin{tabular}{c cccc}
        \multicolumn{1}{c}{} &
        \multicolumn{1}{c}{Iterations} &
        \multicolumn{3}{c}{Hyperparameters} \\ \cline{2-5}
        Type & $p$ & $\gamma$ & $t$ & $\beta$ \\ \hline
        Tuned (opt)     & 15 & 7.1640 & 0.1457 & 0.0545 \\
                        & 24 & 5.2939 & 0.1137 & 0.0835 \\
                        & 30 & 5.5108 & 0.1003 & 0.0536 \\ \hline
        Tuned ($\mu$)   & 15 & 2.0777 & 0.1064 & 0.0663 \\
                        & 30 & 1.9753 & 0.0845 & 0.0344 \\ \hline
        Initialised     & 15 & 1.0 & 0.1 & 0.0667 ($1/15$) \\
                        & 30 & 1.0 & 0.1 & 0.0333 ($1/30$)
    \end{tabular}
    \end{ruledtabular}
    \caption{NV-QWOA hyperparameters. The tuned values maximise either the measurement probability of the optimal solution (opt) or the expectation value of the objective function ($\mu$), and are determined separately for each $p$. The initialised values are those of Eq.~\eqref{eq: initial params}, for which only $\beta=1/p$ depends on $p$.}
    \label{tab: hyperparam table}
\end{table*}

Two tuning criteria are considered. The first, denoted $\mu$, maximises the expectation value of the objective function according to Eq.~\eqref{eq:EV_tuning}. The second, denoted opt, maximises the final measurement probability of the optimal solution. The opt criterion is not practical on quantum hardware, because it requires prior knowledge of the optimal solution and a large number of measurements. We use it here only to establish the best performance attainable with this hyperparameter schedule.

\subsection{Amplification by the NV-QWOA}

Figure~\ref{fig: best result p =15, 30} shows the measurement probability of the optimal solution as a function of iteration. For both $p=15$ and $p=30$, the opt-tuned hyperparameters give the highest final probability, exceeding that of the initialised values by factors of 9.01 and 8.34, respectively. Tuning on the expectation value, which does not require knowledge of the optimal solution, gives intermediate probabilities.

\begin{figure*}
    \centering
    \begin{minipage}[c]{0.49\linewidth}
      \includegraphics[width=0.93\linewidth]{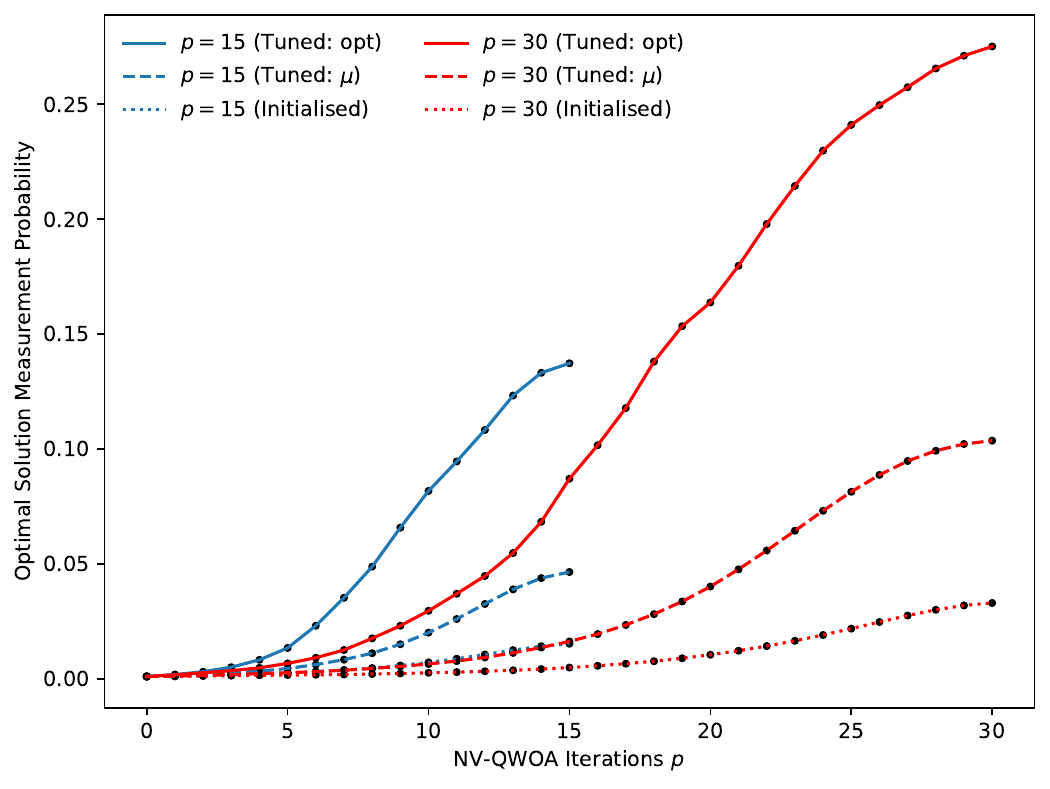}
    \end{minipage}%
    \hfill
    \begin{minipage}[c]{0.49\linewidth}
      \includegraphics[width=\linewidth]{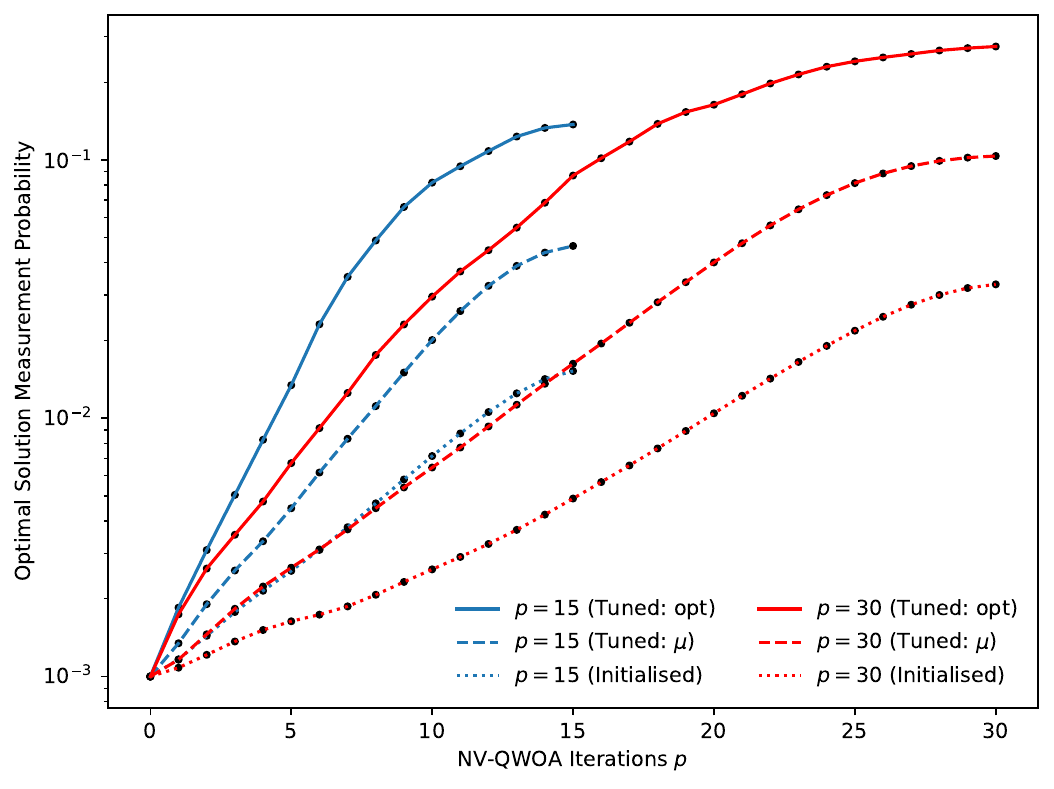}
      \centering
    \end{minipage}%
    \caption{Measurement probability of the optimal solution at each iteration of the NV-QWOA with $p=15$ and $p=30$, for the hyperparameters in Table~\ref{tab: hyperparam table}. Left: linear scale. Right: logarithmic scale.}
    \label{fig: best result p =15, 30}
\end{figure*}

\begin{figure*}
    \centering
    \includegraphics[width=0.99\linewidth]{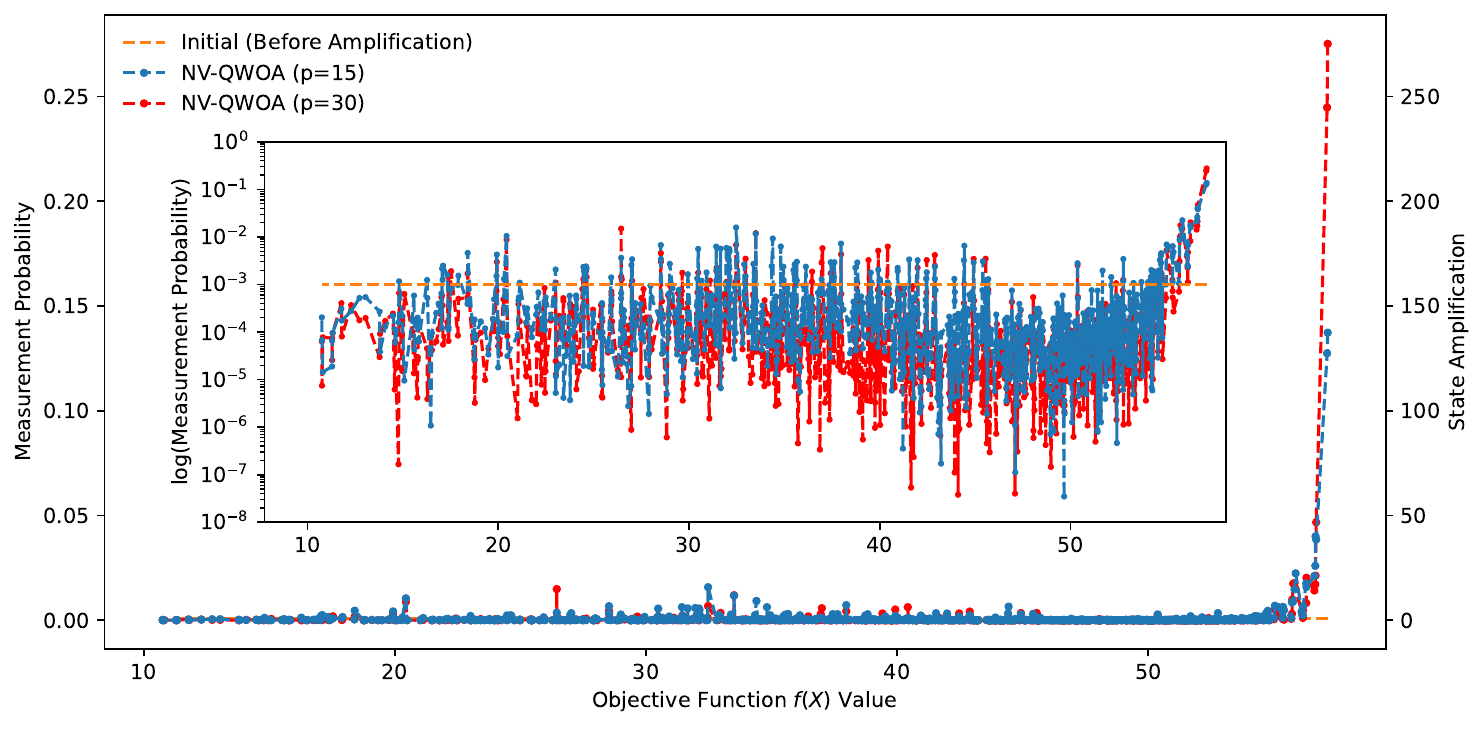}
    \caption{Measurement probability of each solution state as a function of its objective-function value, before and after amplification by the NV-QWOA with opt-tuned hyperparameters. The right axis gives the amplification relative to the uniform superposition. Inset: the same data on a logarithmic scale.}
    \label{fig: amplified states q value p =15, 30}
\end{figure*}

\begin{figure*}
    \centering
    \includegraphics[width=0.95\linewidth]{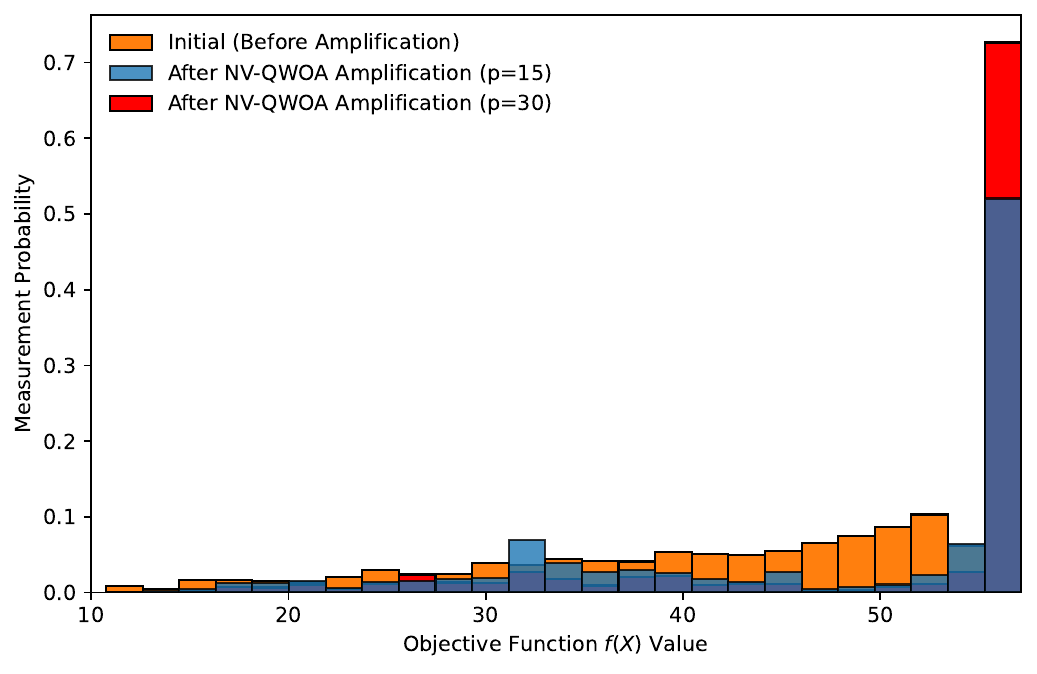}
    \caption{Distribution of measurement probability over objective-function values before and after amplification by the NV-QWOA with opt-tuned hyperparameters.}
    \label{fig: intital Q prob}
\end{figure*}

Figures~\ref{fig: amplified states q value p =15, 30} and \ref{fig: intital Q prob} show the final distributions for the opt-tuned hyperparameters. The NV-QWOA amplifies not only the optimal state but also near-optimal states, while reducing the measurement probability of most suboptimal configurations. The five most probable states have probabilities between 0.0259 and 0.137 for $p=15$ and between 0.0203 and 0.275 for $p=30$, corresponding to mean amplifications of 73.8 and 122, respectively, relative to the uniform superposition. For the ten most probable states, the mean amplification is 46.2 for $p=15$ and 69.0 for $p=30$. In Fig.~\ref{fig: intital Q prob}, the bin containing the highest objective-function values initially holds a total probability of 0.022. This increases to more than 0.5 for $p=15$ and more than 0.7 for $p=30$.

\begin{figure*}
    \centering
    \includegraphics[width=0.99\linewidth]{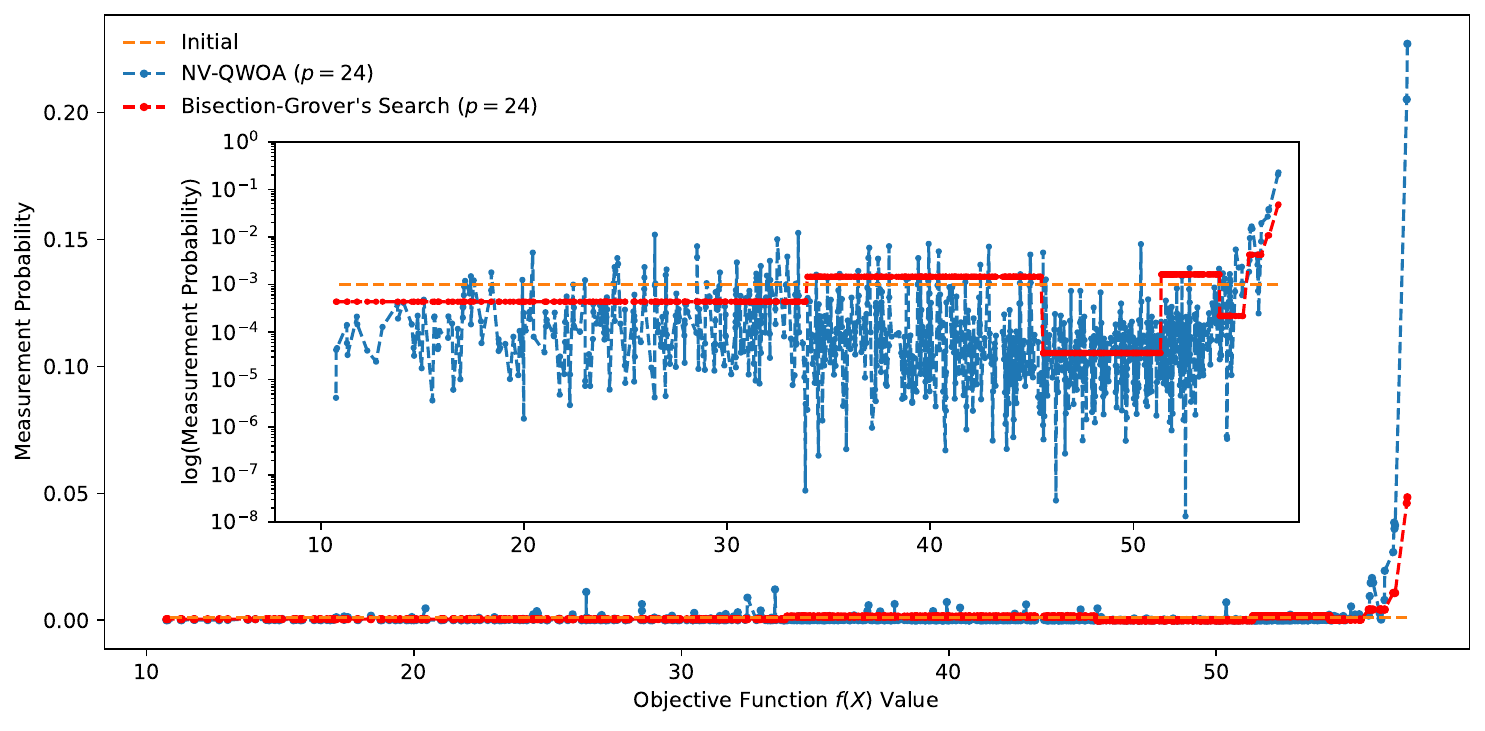}
    \caption{Measurement probability of each solution state as a function of its objective-function value after 24 iterations of the NV-QWOA, with opt-tuned hyperparameters, and of the bisection--Grover search. Inset: the same data on a logarithmic scale.}
    \label{fig: amplified states q value bisection grover}
\end{figure*}

Figure~\ref{fig: amplified states q value bisection grover} compares the NV-QWOA with the bisection--Grover search of Sec.~\ref{sec: bisection grover} at $p=24$. For this instance, the measurement probability of the optimal solution is amplified by a factor of 227 by the NV-QWOA with opt-tuned hyperparameters and by a factor of 48.5 by the bisection--Grover search. Because the opt criterion uses knowledge of the optimal solution, whereas the bisection--Grover search does not, this comparison indicates the best-case performance of the NV-QWOA and does not establish a general advantage over Grover-type search.

\subsection{Optimal single-beam plan}

\begin{figure}
    \centering
    \includegraphics[width=0.65\linewidth]{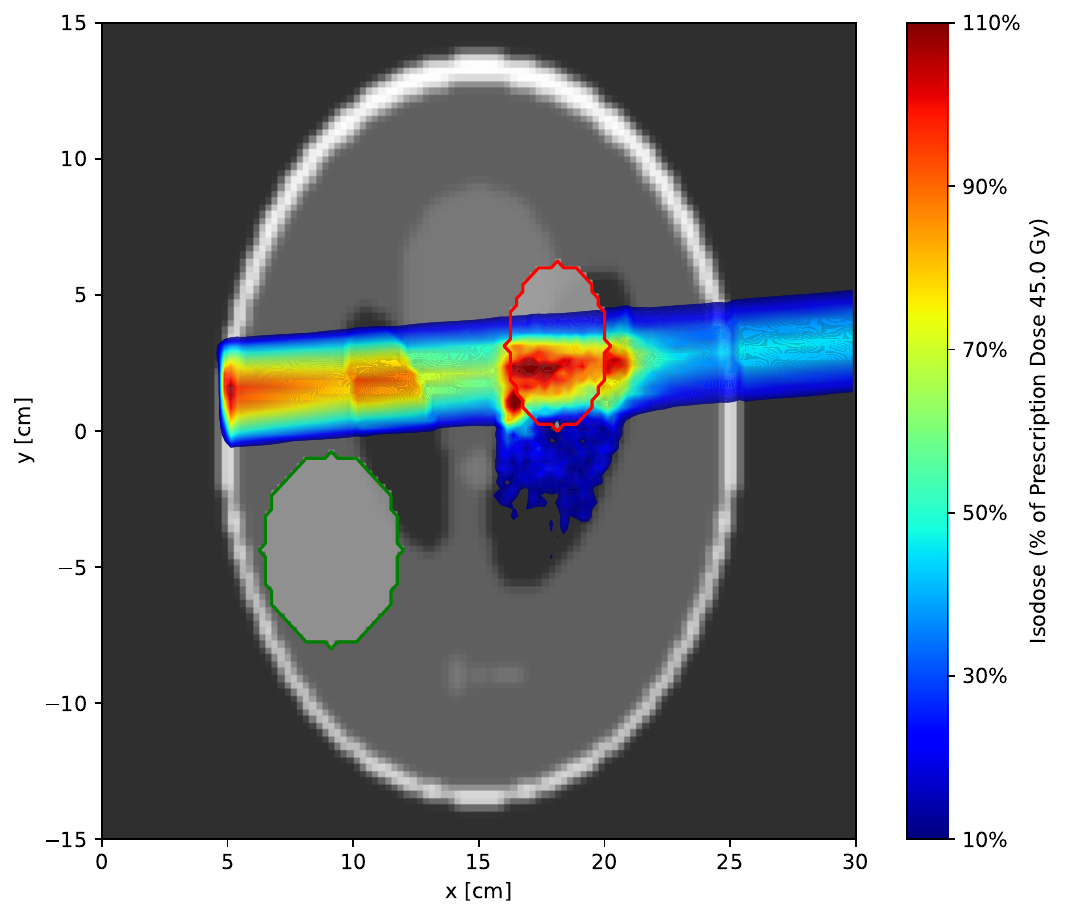}
    \caption{Isodose contours of the optimal single-beam plan, with $f(\mathbf{x}^\star)=57.14$, $V_{95,\mathrm{T}}(\mathbf{x}^\star) =41.75\%$, $D_{\mathrm{CO}}(\mathbf{x}^\star) = 0.07$~Gy, and $D_{\mathrm{S}}(\mathbf{x}^\star) = 109.56$~Gy.}
    \label{fig:optimal isodose}
\end{figure}

The most probable solution after amplification is
\begin{equation*}
    \mathbf{x}^\star = \left[ (x^\star_{\rm beam}, y^\star_{\rm beam}), \theta^\star_{\rm beam}, \sigma^\star_s \right] = \left[ (4.802 \, \text{cm}, 1.383 \, \text{cm}), 4.55^{\circ}, 2.72 \, \text{cm} \right],
\end{equation*}
which coincides with the maximum of $Q$ found by classical search. Figure~\ref{fig:optimal isodose} shows the corresponding isodose contours. Although single beams are not clinically practical and the solution space considered here is highly restricted, this demonstration can be scaled up to larger and more practical beam configurations.

\subsection{Multibeam plans}

\begin{figure}
    \centering
    \includegraphics[width=0.65\linewidth]{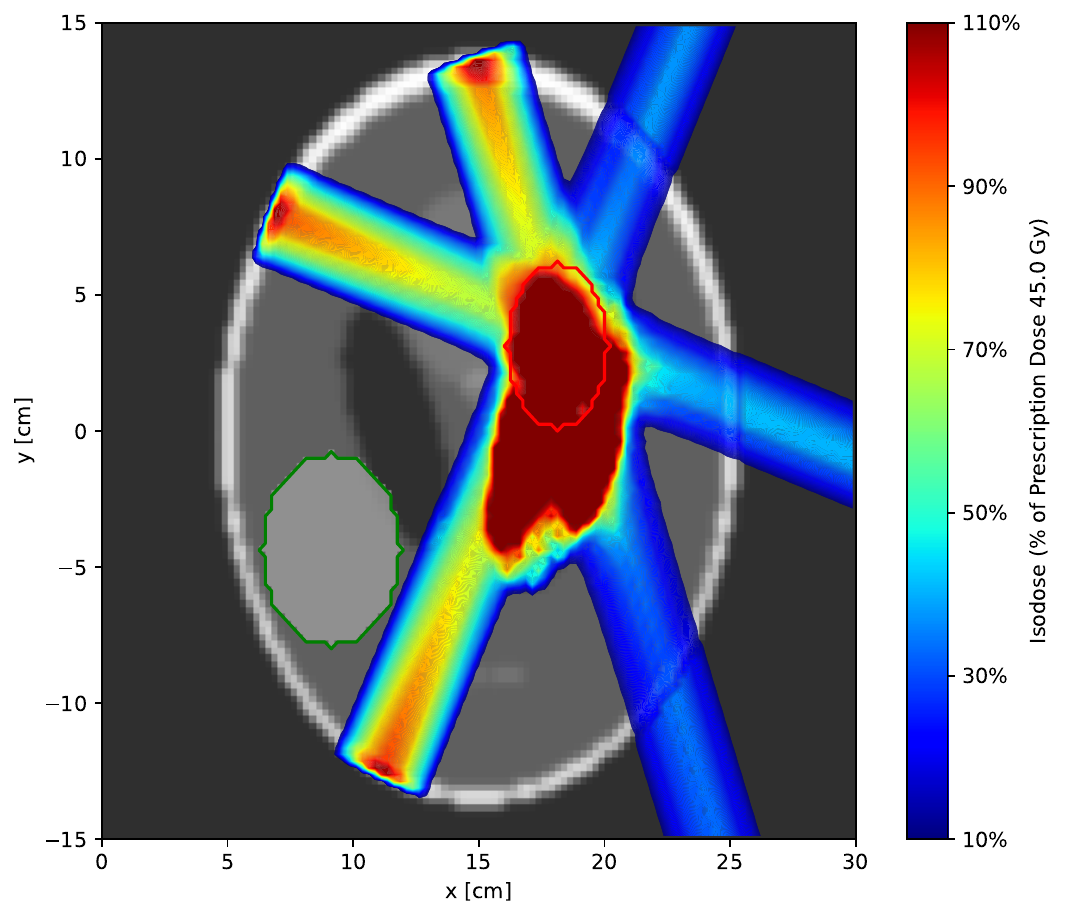}
    \caption{Isodose contours of the best three-beam combination, with $f=119.32$, $V_{95,\mathrm{T}} = 91.92\%$, $D_{\mathrm{CO}} = 0.24$~Gy, and $D_{\mathrm{S}} = 370.94$~Gy.}
    \label{fig:optimal isodose combination}
\end{figure}

Clinical treatments generally combine several beams. We therefore evaluate composite dose distributions for three-beam combinations of the thirty highest-ranked single-beam plans identified by the NV-QWOA. Figure~\ref{fig:optimal isodose combination} shows the combination with the highest objective-function value. Its equally weighted beams rank 14th, 22nd, and 26th as single-beam plans, yet their combined dose distribution gives the maximum objective-function value.

Extending the search to the full set of 1000 single-beam plans would give $1.66 \times 10^8$, $4.14 \times 10^{10}$, and $8.25 \times 10^{12}$ combinations of three, four, and five beams, respectively. This rapid growth makes exhaustive classical search increasingly impractical and further motivates the study of quantum optimisation algorithms for treatment planning.

Clinically, such a plan could be delivered as three separate beams over multiple treatment sessions or, with a step-and-shoot technique, in a single session over a predefined set of treatment angles.

\section{Conclusion}
\label{sec: conclusion}

We have formulated EBRT treatment planning as a combinatorial optimisation problem and applied the NV-QWOA algorithm to a solution space of 1000 single-beam plans evaluated by Monte Carlo simulation. We demonstrated that the NV-QWOA algorithm substantially amplifies the probability of measuring both the optimal plan and a set of near-optimal alternatives. Notably, the best three-beam plan we found does not simply combine the three best individual beams. This suggests that quantum optimisation could prove valuable for multibeam planning, where the number of possible combinations grows rapidly and exhaustive classical search becomes impractical. For the instance studied, and with hyperparameters tuned using knowledge of the optimal solution, the NV-QWOA amplified the optimal plan more strongly than a bisection-based Grover search with the same number of iterations. This comparison does not establish a general advantage over Grover-type search. These results suggest that the NV-QWOA is a promising algorithm for combinatorial optimisation in EBRT treatment planning and related problems in medical physics.

Several extensions are needed to assess the practical value of this approach. Benchmarking against classical local-search heuristics would give a more complete picture of performance, and larger problem instances would show how the algorithm scales towards clinically realistic numbers of beam parameters. The dose simulations could be improved by using more particle histories and clinical CT data, in two or three dimensions, with segmented critical organs. Finally, the objective function was evaluated here by classical MC simulation on the Setonix supercomputer, which accounts for most of the computational cost. MC simulations can in principle be performed in quantum parallel \cite{scriba2025monte}, which could offer a substantial speed-up over classical simulation. Integrating such methods with the NV-QWOA is an important direction for future work.

\begin{acknowledgments}

This research was supported by the Australian Government through the Critical Technologies Challenge Program (CTCP) and the Pawsey Supercomputing Research Centre. We thank Pejman Rowshanfarzad for valuable discussions and comments, James Harris for providing his phase-space data, also Dylan O'Donoghue and Leo Oldfield for discussions regarding NV-QWOA mixers.

\end{acknowledgments}

\bibliography{QC_QWOA}

\end{document}